\documentclass[11pt]{article}

\usepackage[a4paper,margin=1in]{geometry}
\usepackage{amsmath,amssymb,amsthm}
\usepackage[T1]{fontenc}
\usepackage{lmodern}
\usepackage{microtype}
\usepackage[utf8]{inputenc}
\usepackage{graphicx}
\usepackage{tikz}
\usetikzlibrary{arrows,positioning,fit,backgrounds}
\definecolor{proofblue}{RGB}{35,82,124}
\definecolor{proofred}{RGB}{160,53,45}
\tikzset{vertex/.style={circle,draw,fill=white,inner sep=0pt,minimum size=5.5mm},
  chosen/.style={vertex,fill=proofblue!25,very thick},
  edge/.style={line width=.65pt},
  removed/.style={draw=proofred,dashed,line width=.9pt},
  constraint/.style={draw=proofred,densely dashed,line width=.7pt},
  hub/.style={rectangle,draw,rounded corners=1pt,fill=black!7,inner sep=4pt}}
\newcommand{\problem}{\textup{\textsc{2-Club Cluster Edge Deletion}}}
\newcommand{\BED}{\textup{\textsc{Bicluster Edge Deletion}}}
\newcommand{\YES}{\textup{\textsc{Yes}}}
\newcommand{\NO}{\textup{\textsc{No}}}
\newcommand{\HH}{\mathcal{H}}
\newcommand{\LL}{\mathcal{L}}

\newcommand{\girth}{\operatorname{girth}}
\usepackage{booktabs}
\usepackage{array}
\usepackage{enumitem}
\usepackage{hyperref}
\usepackage{orcidlink}

\usepackage{tcolorbox}

\hypersetup{
  pdftitle={Kernelization of 2-Club Cluster Edge Deletion: The Role of Short Cycles},
  pdfauthor={Yuhao Feng, Mingyu Xiao, and Kangyi Tian},
  pdfkeywords={kernelization, edge deletion, girth, cross-composition},
  colorlinks=true,
  linkcolor=proofblue,
  citecolor=proofblue,
  urlcolor=proofblue
}

\newtheorem{theorem}{Theorem}[section]
\newtheorem{lemma}[theorem]{Lemma}
\newtheorem{corollary}[theorem]{Corollary}
\theoremstyle{definition}

\newtheorem{reductionrule}[theorem]{Reduction Rule}
\theoremstyle{remark}

\newcommand{\opt}{\operatorname{opt}}
\newcommand{\diam}{\operatorname{diam}}
\newcommand{\poly}{\operatorname{poly}}
\newcommand{\NP}{\mathbf{NP}}
\newcommand{\coNP}{\mathbf{coNP}}

\newcommand{\Gthirtyfive}{\mathcal{G}_{3,5}}

\title{Kernelization of 2-Club Cluster Edge Deletion:\\The Role of Short Cycles}
\author{%
  Yuhao Feng\,\orcidlink{0009-0009-2113-2794}%
  \qquad
  Mingyu Xiao\thanks{Corresponding author.}\hspace{0.5em}\orcidlink{0000-0002-1012-2373}%
  \qquad
  Kangyi Tian\,\orcidlink{0009-0004-1756-8804}\\[0.4em]
  \normalsize University of Electronic Science and Technology of China, Chengdu, China\\
  \small\href{mailto:1153643128@qq.com}{\texttt{1153643128@qq.com}}%
  \quad
  \href{mailto:myxiao@uestc.edu.cn}{\texttt{myxiao@uestc.edu.cn}}%
  \quad
  \href{mailto:kangyitian947@gmail.com}{\texttt{kangyitian947@gmail.com}}%
}
\date{}

\begin{document}
\maketitle
\begin{abstract}
In \problem, the task is to delete at most $k$ edges from a graph so that each connected component has diameter at most two. We study the kernelization complexity of this problem parameterized by $k$, focusing on how short cycles affect the existence of small kernels. For graphs of girth at least six, we obtain a kernel with at most $6k$ vertices and $5k$ edges. For graphs of girth at least five, we exploit the structure of Moore graphs to obtain a linear kernel with at most $185256k$ vertices and $185255k$ edges. We also give a kernel with at most $4k^2+6k$ vertices for graphs containing neither triangles nor five-cycles, and hence for \BED\ on bipartite graphs. In contrast, we show that \problem\ has no polynomial compression even on connected graphs of girth four containing an induced five-cycle, unless $\NP\subseteq\coNP/\poly$. This resolves an open problem in kernelization. In addition, we establish the NP-completeness of the problem on bipartite graphs of arbitrarily large fixed girth and on graphs of any prescribed finite girth, showing that our positive kernelization results apply to NP-complete restrictions of the problem.
\end{abstract}

\section{Introduction}
Graph clustering seeks to partition the vertices of a graph into groups that reflect its internal connectivity. A particularly natural model is to require each cluster to be a clique. Relaxing the adjacency requirement to allow paths of length at most two within each cluster leads to the notion of a \emph{2-club}: a connected graph of diameter at most two. This relaxation accommodates missing edges inside a cluster while retaining a strong form of local connectivity. In the \problem\ problem, given a graph $G$ and a nonnegative integer $k$, one asks whether deleting at most $k$ edges can turn $G$ into a disjoint union of 2-clubs. We study the problem parameterized by the deletion budget $k$.

Liu, Zhang, and Zhu~\cite{Liu2012} established the NP-completeness and fixed-parameter tractability of \problem. Subsequent work improved its parameterized running time using branching algorithms~\cite{AbuKhzam2023,Tsur2024}. Other modification operations, including edge insertions, vertex deletions, and vertex splitting, give rise to related but distinct 2-club clustering problems~\cite{Figiel2021,AbuKhzam2025}. In particular, their solutions need not have the same structure as those obtained using edge deletions alone.

The existence of a polynomial kernel for \problem\ on general graphs has been an open question since Liu et al.\ introduced the problem in 2012~\cite{Liu2012}. The question was revisited by Figiel et al.~\cite{Figiel2021}, who established a kernelization lower bound for the vertex-deletion variant but left the edge-deletion variant unresolved, and was highlighted by Crespelle et al.\ in their survey~\cite[Open Problem~3.12]{Crespelle2023}. More recently, Gaikwad~\cite{Gaikwad2026} obtained an $O(k^5)$-vertex kernel for interval graphs, while explicitly leaving the general-graph case open. We resolve this longstanding open problem negatively under the standard complexity assumption, even on triangle-free graphs, and investigate the role of short cycles in determining which restrictions of the problem admit polynomial kernels.

\paragraph{Our results.}
We establish a sharp dichotomy in the kernelization complexity of
\problem\ on graphs of girth exactly four. Forbidding five-cycles
yields a polynomial kernel, whereas even the restriction to connected
graphs containing a five-cycle admits no polynomial compression
unless $\NP\subseteq\coNP/\poly$. Table~\ref{tab:main-results}
summarizes our results. We use $\{C_3,C_5\}$-free to denote graphs containing neither triangles nor induced five-cycles.

\begin{table}[htbp]
\centering\small
\renewcommand{\arraystretch}{1.18}
\begin{tabular*}{\linewidth}{@{\extracolsep{\fill}}lll@{}}
\toprule
Input graph class & Result & Reference \\
\midrule
\multicolumn{3}{@{}l}{\textbf{Kernelization upper bounds}}\\
Girth at least $6$ & $6k$ vertices and $5k$ edges & Theorem~\ref{thm:girth6-kernel}\\
Girth at least $5$ & $185256k$ vertices and $185255k$ edges & Theorem~\ref{thm:girth5-kernel}\\
$\{C_3,C_5\}$-free & $4k^2+6k$ vertices & Theorem~\ref{thm:quadratic-kernel}\\
Bipartite (\BED) & $4k^2+6k$ vertices & Corollary~\ref{cor:bicluster-kernel}\\
\midrule
\multicolumn{3}{@{}l}{\textbf{Kernelization lower bounds}}\\
Connected, girth exactly $4$, with an induced $C_5$ & No polynomial compression$^{\dagger}$ & Theorem~\ref{thm:lower-bound}\\
Triangle-free or general graphs & No polynomial kernel$^{\dagger}$ & Corollary~\ref{cor:no-kernel-general}\\
\midrule
\multicolumn{3}{@{}l}{\textbf{Classical complexity}}\\
Bipartite, girth at least $g$ (any fixed $g\ge6$) & NP-complete & Theorem~\ref{thm:np-hard-girth}\\
Girth exactly $g$ (any fixed $g\ge3$) & NP-complete & Corollary~\ref{cor:np-hard-exact-girth}\\
\bottomrule
\end{tabular*}
\caption{Overview of the kernelization and NP-complexity results for the parameter $k$. $^{\dagger}$Unless $\NP\subseteq\coNP/\poly$.
}\label{tab:main-results}
\end{table}

The upper bounds are based on structural characterizations of the connected components that may occur after the deletions. At girth at least six, each such component is a star. At girth at least five, nonstar components are possible, but they must be Moore graphs of diameter two; the Hoffman--Singleton theorem~\cite{HoffmanSingleton1960} bounds their degree and, consequently, their size by absolute constants. These observations yield vertex-deletion rules and linear-size kernels. If we instead forbid five-cycles in addition to triangles, every feasible component is a complete bipartite graph (or an isolated vertex). A reduction rule for vertices with identical open neighborhoods then leads to a quadratic bound on the number of vertices.

To establish the lower bound, we construct an OR-cross-composition from \textsc{Vertex Cover} that produces a connected triangle-free graph containing both a four-cycle and an induced five-cycle. The construction uses a binary tree to select one input instance and a family of independent sets to impose distance-two constraints. This allows us to encode an arbitrarily large number of input instances while keeping the deletion budget polynomial in the maximum input length and the logarithm of the number of instances. Our lower bound thus complements the upper bounds: forbidding either four-cycles or five-cycles in triangle-free graphs suffices for polynomial kernelization, whereas the class of connected triangle-free graphs containing both types of cycles admits no polynomial compression under the standard complexity assumption.

Finally, we show that the positive kernelization results do not arise from polynomial-time solvability of the restricted problems. A subdivision-based reduction proves NP-completeness even for bipartite input graphs with arbitrarily large fixed girth.

\paragraph{Relation to other kernelization results.}
On graphs of girth at least six, \problem\ coincides with \textsc{Starforest Deletion}. Bathie, Bousquet, and Pierron~\cite{Bathie2021} gave a $(4k+2)$-vertex kernel for the latter problem on general graphs. Their reduction rules may merge star centers and thus need not preserve girth. In contrast, our reduction rules use only vertex deletions, preserving the girth restriction throughout the preprocessing.

On bipartite graphs, \problem\ coincides with \BED, the edge-deletion variant of \textsc{Bicluster Editing}. Guo et al.~\cite{Guo2008} studied reductions based on vertices with identical open neighborhoods for the editing problem; Lafond~\cite{Lafond2024} subsequently identified a flaw in the claimed $4k$-vertex kernel and established a $4.5k$-vertex kernel for \textsc{Bicluster Editing}. Because that problem allows both edge insertions and deletions, an equivalent reduced editing instance does not in itself constitute a kernel for the deletion-only variant. Our quadratic vertex kernel holds for the latter and, more generally, for \problem\ on $\{C_3,C_5\}$-free graphs, including nonbipartite inputs. Also relevant is recent work by Gaikwad~\cite{GaikwadStructural2026} on $s$-club cluster edge deletion parameterized by the vertex cover number of the input graph. In contrast, we obtain our lower bounds with respect to the deletion budget itself.

\paragraph{Organization.}
Section~\ref{sec:preliminaries} introduces the notation and basic structural properties of 2-clubs.
Section~\ref{sec:girth-six} and Section~\ref{sec:girth-five} obtain linear kernels for graphs of girth at least six and graphs of girth at least five, respectively.
Section~\ref{sec:quadratic} gives a kernel with at most $4k^2+6k$ vertices for $\{C_3,C_5\}$-free graphs, and hence for \BED\ on bipartite graphs.
Section~\ref{sec:lower-bound} uses an OR-cross-composition from \textsc{Vertex Cover} to rule out polynomial compression on connected graphs of girth exactly four containing an induced five-cycle, unless $\NP\subseteq\coNP/\poly$, thereby settling the polynomial kernelization question on general graphs.
Section~\ref{sec:np-hardness} establishes NP-completeness on bipartite graphs of girth at least $g$ for every fixed $g\ge 6$, and on graphs of girth exactly $g$ for every fixed $g\ge 3$, including bipartite graphs of girth exactly four. Finally, Section~\ref{sec:discussion} concludes with directions for further research.
\section{Preliminaries}\label{sec:preliminaries}
\paragraph{Graphs and notation.}
All graphs are finite, simple, and undirected. For a graph $G$, let $V(G)$ and $E(G)$ denote its vertex and edge sets, respectively. For a vertex $v\in V(G)$, its open and closed neighborhoods are denoted by $N_G(v)$ and $N_G[v]=N_G(v)\cup\{v\}$. For $U\subseteq V(G)$, let $G[U]$ denote the subgraph induced by $U$, and write $G-U=G[V(G)\setminus U]$. For $F\subseteq E(G)$, let $G-F=(V(G),E(G)\setminus F)$, and let $V(F)$ be the set of endpoints of the edges in $F$. The distance between two vertices is the length of a shortest path between them (or infinity if no such path exists). The diameter of a graph $H$, denoted by $\diam(H)$, is the maximum distance between any two of its vertices. A single vertex has diameter zero. We regard $K_1$ and $K_2$ as stars, and $K_1$ as a trivial biclique.

The \emph{girth} of a graph is the length of a shortest cycle, taken to be infinity for a forest. For a graph family $\mathcal{F}$, a graph is $\mathcal{F}$-free if it contains no induced subgraph isomorphic to a member of $\mathcal{F}$. Since every five-cycle in a triangle-free graph is chordless, a $\{C_3,C_5\}$-free graph contains neither a triangle nor a five-cycle, even as a non-induced subgraph. Let $\mathcal{G}_{\ge g}$ denote the class of graphs of girth at least $g$, and let $\Gthirtyfive$ denote the class of $\{C_3,C_5\}$-free graphs. Both classes are closed under vertex and edge deletions.

\begin{tcolorbox}[colback=white,colframe=black,title=\textsc{2-Club Cluster Edge Deletion}]
\textbf{Input:} A graph $G=(V,E)$ and a nonnegative integer $k$.\\
\textbf{Parameter:} The deletion budget $k$.\\
\textbf{Question:} Is there a set $F\subseteq E$ of at most $k$ edges such that every connected component of $G-F$ has diameter at most two?
\end{tcolorbox}

We call such a set $F$ (without regard to the budget) a \emph{feasible deletion set} for $G$, and denote the minimum size of a feasible deletion set by $\opt(G)$.

\paragraph{Kernelization and compression.}
A parameterized problem is fixed-parameter tractable if an instance $(x,k)$ can be decided in time $f(k)|x|^{O(1)}$ for some computable function $f$. A \emph{kernelization algorithm} is a polynomial-time algorithm that maps an instance $(x,k)$ to an equivalent instance $(x',k')$ of the same problem with $|x'|+k'\le g(k)$ for some computable function $g$. If $g$ is a polynomial, the algorithm is a \emph{polynomial kernel}. A \emph{polynomial compression} maps $(x,k)$ in polynomial time to an equivalent instance of a possibly different decision problem whose encoding length is polynomially bounded in $k$. In particular, a polynomial kernel implies a polynomial compression. We use the term \emph{vertex kernel} when specifying a bound on the number of vertices of the reduced graph, and \emph{linear kernel} for a kernel with $O(k)$ vertices and $O(k)$ edges.

A reduction rule is \emph{safe} if its application preserves the answer to the instance. Our reduction rules preserve the deletion budget and the respective input graph class. We handle the case $k=0$ directly by testing the component diameters. Whenever the answer is determined during preprocessing, we may return a fixed instance, such as $(K_1,0)$ for \YES\ or $(P_4,0)$ for \NO. Both graphs belong to $\mathcal{G}_{\ge g}$ for every $g$ and to $\Gthirtyfive$. The explicit size bounds in the following sections are for $k\ge 1$.

\paragraph{Basic structural properties.}
We first characterize 2-clubs of girth at least six and establish two properties of feasible deletion sets that will be used throughout the kernel analyses.

\begin{lemma}\label{lemma:2club-girth6-star}
Every 2-club of girth at least six is a star.
\end{lemma}
\begin{proof}
Let $H$ be a 2-club of girth at least six. If $H$ contains a cycle, choose four consecutive vertices $v_0,v_1,v_2,v_3$ on a shortest cycle. The edge $v_0v_3$ is absent, as it would form a four-cycle. Since $\diam(H)\le 2$, the vertices $v_0$ and $v_3$ have a common neighbor $x$. Triangle-freeness guarantees that $x\notin\{v_1,v_2\}$. Hence $v_0v_1v_2v_3xv_0$ is a five-cycle, a contradiction. Thus $H$ is a tree of diameter at most two, and is therefore a star.
\end{proof}

\begin{reductionrule}\label{rule:remove-solved}
If $G$ contains a connected component of diameter at most two, remove that component and leave $k$ unchanged.
\end{reductionrule}

Reduction Rule~\ref{rule:remove-solved} is safe because an existing 2-club component can be retained without deleting any of its edges.

\begin{lemma}\label{lemma:induced-output}
Let $F$ be an optimal deletion set for $G$. Every edge in $F$ joins two distinct connected components of $G-F$. Consequently, every connected component of $G-F$ is an induced subgraph of $G$.
\end{lemma}
\begin{proof}
If an edge $e\in F$ has both endpoints in the same component of $G-F$, restoring $e$ neither merges components nor increases any distance within that component. This contradicts the optimality of $F$.
\end{proof}

\begin{lemma}\label{lemma:component-accounting}
Suppose Reduction Rule~\ref{rule:remove-solved} is inapplicable to a \YES-instance $(G,k)$. For any feasible deletion set $F$ with $|F|\le k$, let $X=V(F)$ and let $t$ be the number of connected components of $G-F$. Then $G$ has at most $k$ connected components, $|X|\le 2k$, and $t\le 2k$.
\end{lemma}
\begin{proof}
Every connected component of $G$ has diameter at least three and must contain an edge of $F$. Thus there are at most $|F|\le k$ such components. Clearly, $|X|\le 2|F|\le 2k$. Every connected component of $G-F$ must contain a vertex of $X$: otherwise, it is also a connected component of $G$ of diameter at most two, contradicting the inapplicability of Reduction Rule~\ref{rule:remove-solved}. It follows that $t\le |X|\le 2k$.
\end{proof}

\section{A Linear Kernel at Girth at Least Six}\label{sec:girth-six}
By Lemma~\ref{lemma:2club-girth6-star}, feasible solutions on graphs of girth at least six yield star forests. A star can be arbitrarily large, but the following exchange argument shows that its leaf edges can be handled locally. Throughout, a leaf of the input graph means a vertex of degree one.

\begin{figure}[tbp]
  \centering
  \begin{tikzpicture}[font=\small]
    \begin{scope}
      \node[vertex,label=above:$c$] (c) at (0,0) {};
      \node[vertex] (p) at (-1,0.75) {};
      \node[vertex] (q) at (-1,-0.75) {};
      \node[vertex,label=above:$v$] (v) at (1.25,0) {};
      \node[vertex,label=above:$\ell$] (l) at (2.5,0) {};
      \draw[edge] (p)--(c)--(q);
      \draw[edge] (c)--(v);
      \draw[removed] (v)--(l);
      \node[anchor=north] at (0.75,-1.10)
        {Before: $v\ell\in F$, $cv\notin F$};
    \end{scope}
    \draw[->,thick] (3.05,0)--(4.1,0);
    \begin{scope}[xshift=5.65cm]
      \node[vertex,label=above:$c$] (cc) at (0,0) {};
      \node[vertex] (pp) at (-1,0.75) {};
      \node[vertex] (qq) at (-1,-0.75) {};
      \node[vertex,label=above:$v$] (vv) at (1.25,0) {};
      \node[vertex,label=above:$\ell$] (ll) at (2.5,0) {};
      \draw[edge] (pp)--(cc)--(qq);
      \draw[removed] (cc)--(vv);
      \draw[edge] (vv)--(ll);
      \node[anchor=north] at (0.75,-1.10)
        {After: $F'=(F\setminus\{v\ell\})\cup\{cv\}$};
    \end{scope}
  \end{tikzpicture}
  \caption{The leaf-edge exchange from Lemma~\ref{lemma:preserving-leaf-edges}.
  Solid edges are retained and dashed edges are deleted. The vertex $\ell$ is
  an original leaf. Each panel shows a union of stars after the dashed edge
  is removed, and $|F'|=|F|$. Since $cv$ is not an original leaf edge, the
  exchange increases the number of preserved original leaf edges. Additional
  leaves at $c$ are omitted.}
  \label{fig:leafexchange}
\end{figure}
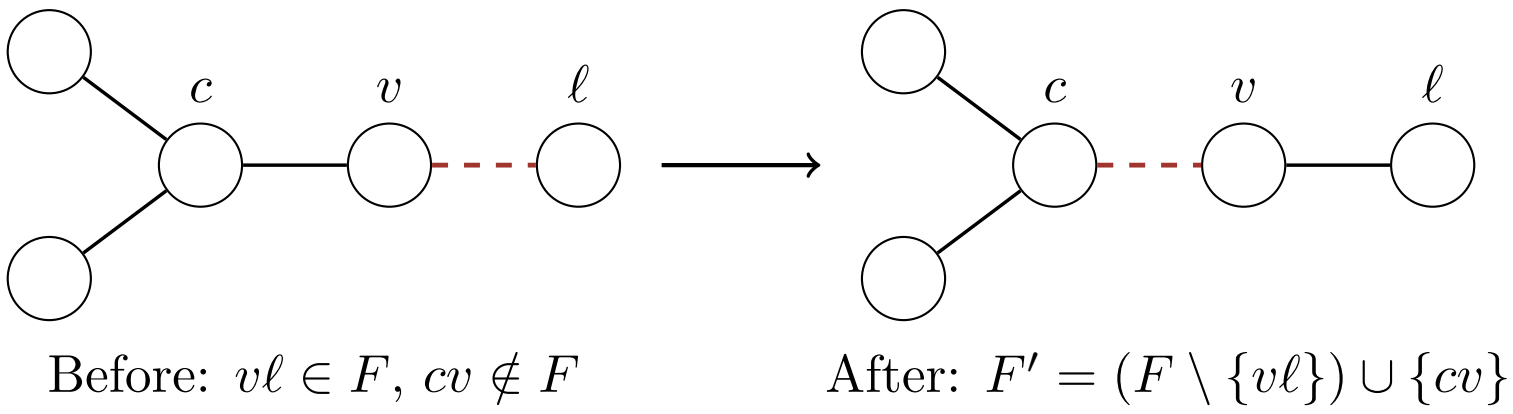

\begin{lemma}[Preserving leaf edges]\label{lemma:preserving-leaf-edges}
Every graph $G\in\mathcal{G}_{\geq6}$ admits an optimal deletion set that contains no edge incident with a leaf of $G$.
\end{lemma}
\begin{proof}
Among the optimal deletion sets for $G$, choose one, $F$, that minimizes the number of deleted edges incident with leaves of $G$. Suppose $v\ell\in F$, where $\ell$ is a leaf of $G$, and let $H$ be the connected component of $G-F$ containing $v$. By Lemma~\ref{lemma:2club-girth6-star}, $H$ is a star. If $H$ can be regarded as a star centered at $v$ (including $K_1$ and $K_2$), restoring $v\ell$ preserves this structure and contradicts the optimality of $F$.

Thus $H$ has at least three vertices and is centered at a vertex $c\neq v$. The set $F'=(F\setminus\{v\ell\})\cup\{cv\}$ is also feasible: the vertices $v$ and $\ell$ form a $K_2$ component, and $H-v$ remains a star centered at $c$ (see Figure~\ref{fig:leafexchange}). Since neither $v$ nor $c$ has degree one in $G$, the set $F'$ has the same size as $F$ but contains fewer deleted edges incident with leaves of $G$, contradicting our choice of $F$.
\end{proof}

\begin{reductionrule}[One leaf per support vertex]\label{rule:one-leaf-per-support}
If a vertex $v$ has at least two leaf neighbors, delete one of them and leave $k$ unchanged.
\end{reductionrule}

\begin{lemma}\label{lemma:one-leaf-safe}
Reduction Rule~\ref{rule:one-leaf-per-support} is safe on $\mathcal{G}_{\geq6}$.
\end{lemma}
\begin{proof}
Let $\ell_1,\ell_2$ be two leaf neighbors of $v$ in $G$, and set $G'=G-\ell_1$. Every feasible deletion set for $G$ restricts to a feasible deletion set for $G'$, since every induced subgraph of a star forest is a star forest.

Conversely, by Lemma~\ref{lemma:preserving-leaf-edges}, $G'$ admits an optimal deletion set $F'$ that retains the edge $v\ell_2$. The component containing this edge in $G'-F'$ is a star, which can be regarded as centered at $v$ since $\ell_2$ has degree one in $G'$. Restoring $\ell_1$ and its edge to $v$ preserves the star. Hence $F'$ is also feasible for $G$, establishing $\opt(G)=\opt(G')$.
\end{proof}

\begin{theorem}\label{thm:girth6-kernel}
On graphs of girth at least six, \problem\ admits a kernel with at most $6k$ vertices and $5k$ edges.
\end{theorem}
\begin{proof}
Apply Reduction Rules~\ref{rule:remove-solved} and~\ref{rule:one-leaf-per-support} exhaustively. Both rules can be checked in polynomial time, decrease the number of vertices, and preserve the girth restriction.

Suppose the reduced instance $(G,k)$ is a \YES-instance, and fix a feasible deletion set $F$ of size at most $k$. Let $X=V(F)$ and let $H_1,\ldots,H_t$ be the connected components of $G-F$. By Lemma~\ref{lemma:component-accounting}, $|X|\le 2k$ and $t\le 2k$. Each $H_i$ is a star. A leaf of $H_i$ outside $X$ has lost no incident edge and hence is a leaf of $G$. By the inapplicability of Reduction Rule~\ref{rule:one-leaf-per-support}, the center of $H_i$ has at most one such neighbor. Including its center, $H_i$ has at most two vertices outside $X$ (the same bound clearly holds for a singleton). Consequently,
\[
 |V(G)|\le |X|+2t\le 6k.
\]
Moreover, the star forest $G-F$ has exactly $|V(G)|-t$ edges. Hence
\[
 |E(G)|=|F|+|V(G)|-t\le k+|X|+t\le 5k.
\]
If either bound is violated, output $(P_4,0)$; otherwise, return $(G,k)$.
\end{proof}

Both bounds are tight for these two reduction rules: the disjoint union of $k$ copies of $P_6$ requires exactly $k$ deletions and is irreducible, with $6k$ vertices and $5k$ edges.

\section{A Linear Kernel at Girth at Least Five}\label{sec:girth-five}
Allowing five-cycles introduces 2-clubs that are not stars. The main observation of this section is that every such 2-club has bounded size, by a classical theorem on Moore graphs. This allows us to replace the one-leaf reduction of Section~\ref{sec:girth-six} by a constant bound on the number of leaves per vertex.

\subsection{Structure of 2-Clubs of Girth at Least Five}
A \emph{Moore graph of diameter two}~\cite{HoffmanSingleton1960} is a $d$-regular graph of diameter two and girth five with $d^2+1$ vertices.

\begin{lemma}\label{lemma:2club-girth5-structure}
Every 2-club $H$ of girth at least five is either a star or a Moore graph of diameter two. In the latter case, $H$ is $d$-regular for some $d\in\{2,3,7,57\}$, with at most $3250$ vertices and $92625$ edges.
\end{lemma}
\begin{proof}
Assume $H$ has at least two vertices. Let $A$ be its adjacency matrix, $D$ its diagonal matrix of degrees, $I$ the identity matrix, and $J$ the all-ones matrix. Adjacent vertices have no common neighbor by triangle-freeness. Distinct nonadjacent vertices have exactly one common neighbor by the diameter bound and the absence of four-cycles. It follows that
\[
 A^2+A=J+D-I.
\]
The matrix $A$ therefore commutes with $J+D$. Comparing the $(u,v)$-entries of $A(J+D)$ and $(J+D)A$ yields
\[
 (d(u)-d(v))(1-A_{uv})=0,
\]
where $d(u)$ denotes the degree of $u$ in $H$. In particular, any two nonadjacent vertices have equal degrees.

If the complement $\overline{H}$ is connected, this equality implies that $H$ is regular, say of degree $d$. If $d=1$, then $H\cong K_2$ is a star. Otherwise, counting the vertices at distances zero, one, and two from any vertex gives
\[
 |V(H)|=1+d+d(d-1)=d^2+1,
\]
since there are neither triangles nor four-cycles. By Lemma~\ref{lemma:2club-girth6-star}, a regular graph of degree at least two cannot have girth at least six and diameter at most two. Thus $H$ is a Moore graph of diameter two. The Hoffman--Singleton theorem~\cite{HoffmanSingleton1960} implies that $d\in\{2,3,7,57\}$, and therefore
\[
 |V(H)|\le 57^2+1=3250,\qquad
 |E(H)|\le \frac{57(57^2+1)}{2}=92625.
\]

Finally, suppose $\overline{H}$ is disconnected. Its distinct connected components are pairwise completely adjacent in $H$. Since $H$ contains no triangle, $\overline{H}$ has exactly two connected components. One of them must be a singleton $\{c\}$, as otherwise $H$ contains a four-cycle with two vertices from each component. The remaining vertices form an independent set in $H$ by triangle-freeness. Hence $H$ is a star centered at $c$.
\end{proof}

The degrees $2,3,7$ correspond to $C_5$, the Petersen graph, and the Hoffman--Singleton graph, respectively. Our argument uses only the bound $d\le 57$ and does not require the existence of a Moore graph of degree $57$.

\subsection{Bounding Leaves via Moore Graph Size}
Set $M=92625$, an upper bound on the number of edges in any Moore graph of diameter two, and let $L=M+1=92626$.

\begin{lemma}[Large leaf neighborhoods force a star]\label{lemma:many-leaves-force-star}
Let $G\in\mathcal{G}_{\geq5}$. If a vertex $v$ has at least $L$ leaf neighbors in $G$, then there exists an optimal deletion set that retains all their incident edges and places $v$ at the center of a star component.
\end{lemma}
\begin{proof}
Let $F$ be an optimal deletion set for $G$, and let $H$ be the connected component of $G-F$ containing $v$. Denote the set of leaf neighbors of $v$ in $G$ by $U$.

Suppose first that $H$ is a Moore graph of diameter two. Since $H$ has minimum degree at least two, $U$ is disjoint from $V(H)$, and all edges from $v$ to $U$ belong to $F$. Delete all edges of $H$ not incident with $v$ and restore all edges from $v$ to $U$. These operations replace $H$ and the isolated vertices in $U$ by a star centered at $v$ and possibly some isolated vertices. They add at most $M$ edges to the deletion set while removing at least $L=M+1$ edges from it, contradicting optimality.

By Lemma~\ref{lemma:2club-girth5-structure}, $H$ is therefore a star. If $H$ can be centered at $v$, restoring any deleted edges from $v$ to $U$ preserves the star and does not increase the solution size. Otherwise, $H$ has at least three vertices and is centered at a vertex $c\neq v$. All edges from $v$ to $U$ are then deleted. Deleting $cv$ and restoring these at least two edges produces two star components and strictly reduces the solution size, again a contradiction.
\end{proof}

\begin{reductionrule}[Constant leaf cap]\label{rule:constant-leaf-cap}
If a vertex $v$ has more than $L$ leaf neighbors in $G$, delete one of them and leave $k$ unchanged.
\end{reductionrule}

\begin{lemma}\label{lemma:constant-leaf-safe}
Reduction Rule~\ref{rule:constant-leaf-cap} is safe on $\mathcal{G}_{\geq5}$.
\end{lemma}
\begin{proof}
Let $\ell$ be the leaf removed by the rule, let $v$ be its neighbor, and set $G'=G-\ell$. Every feasible deletion set for $G$ restricts to one for $G'$, since a vertex of degree at most one cannot be an internal vertex of a shortest path between any two other vertices.

Conversely, $v$ has at least $L$ leaf neighbors in $G'$. By Lemma~\ref{lemma:many-leaves-force-star}, $G'$ admits an optimal deletion set $F'$ in which $v$ is the center of a star. Restoring $\ell$ and its incident edge preserves the star, so $F'$ is feasible for $G$ as well. Thus $\opt(G)=\opt(G')$.
\end{proof}

\begin{theorem}\label{thm:girth5-kernel}
On graphs of girth at least five, \problem\ admits a kernel with at most $185256k$ vertices and $185255k$ edges.
\end{theorem}
\begin{proof}
Apply Reduction Rules~\ref{rule:remove-solved} and~\ref{rule:constant-leaf-cap} exhaustively in polynomial time. Suppose the reduced instance $(G,k)$ is a \YES-instance, and let $F$ be a feasible deletion set of size at most $k$. Set $X=V(F)$, and let $H_1,\ldots,H_t$ be the connected components of $G-F$. We have $|X|\le 2k$ and $t\le 2k$ by Lemma~\ref{lemma:component-accounting}.

If $H_i$ is a star, its leaves outside $X$ are also leaves of $G$, of which its center has at most $L$ by the inapplicability of Reduction Rule~\ref{rule:constant-leaf-cap}. Hence
\[
 |V(H_i)|\le |V(H_i)\cap X|+L+1,
 \qquad
 |E(H_i)|\le |V(H_i)\cap X|+L .
\]
By Lemma~\ref{lemma:2club-girth5-structure}, the same inequalities hold for any nonstar component $H_i$, since it has at most $3250\le L+1$ vertices and $M<L$ edges. Summing over all components gives
\[
\begin{aligned}
 |V(G)|&\le |X|+(L+1)t\le (2L+4)k=185256k,\\
 |E(G)|&\le |F|+|X|+Lt\le (2L+3)k=185255k.
\end{aligned}
\]
If either bound is violated, return $(P_4,0)$; otherwise, return $(G,k)$.
\end{proof}

\section{A Quadratic Vertex Kernel on \texorpdfstring{$\{C_3,C_5\}$}{\{C3, C5\}}-Free Graphs}\label{sec:quadratic}
We next allow four-cycles while forbidding triangles and five-cycles. Instead of stars and bounded-size Moore graphs, the feasible output components are now bicliques. To bound their size, we exploit their repeated neighborhoods.

\begin{lemma}\label{lemma:2club-biclique}
Every 2-club in $\Gthirtyfive$ is a biclique.
\end{lemma}
\begin{proof}
Let $H\in\Gthirtyfive$ be a 2-club. Suppose $H$ contains an odd cycle, and let $C$ be a shortest odd cycle in $H$. Since $H$ has no triangles or five-cycles, $C$ is an induced cycle of length at least seven. For four consecutive vertices $v_0,v_1,v_2,v_3$ of $C$, the vertices $v_0$ and $v_3$ are nonadjacent and have a common neighbor $x$ by the diameter bound. Triangle-freeness implies $x\notin\{v_1,v_2\}$. Thus $v_0v_1v_2v_3xv_0$ is a five-cycle, a contradiction.

Hence $H$ is bipartite. If $H$ has at least two vertices, then any two vertices in opposite parts are at odd distance, and since $\diam(H)\le 2$, they must be adjacent. Therefore $H$ is a biclique.
\end{proof}

It follows that \problem\ on $\Gthirtyfive$ is equivalent to deleting at most $k$ edges to obtain a disjoint union of bicliques. In particular, on bipartite graphs this is precisely \BED. Notice that $\Gthirtyfive$ strictly contains the class of bipartite graphs: for instance, $C_7$ belongs to $\Gthirtyfive$.

Two distinct vertices $u$ and $v$ are \emph{false twins} if $N_G(u)=N_G(v)$. The equivalence classes defined by equality of open neighborhoods are independent sets; we refer to them as false-twin classes.

\begin{reductionrule}[False-twin cap]\label{rule:false-twin-cap}
If $G$ contains a false-twin class of more than $k+1$ vertices, delete one vertex of the class and leave $k$ unchanged.
\end{reductionrule}

\begin{lemma}\label{lemma:false-twin-safe}
Reduction Rule~\ref{rule:false-twin-cap} is safe on $\Gthirtyfive$.
\end{lemma}
\begin{proof}
Let $U$ be a false-twin class of size at least $k+2$, let $v\in U$, and set $G'=G-v$. By Lemma~\ref{lemma:2club-biclique}, the components resulting from any feasible deletion set in $G$ are bicliques. Since every induced subgraph of a disjoint union of bicliques has the same property, every feasible deletion set for $G$ restricts to one for $G'$.

Conversely, let $F'$ be a feasible deletion set for $G'$ of size at most $k$. As $U\setminus\{v\}$ is an independent set of at least $k+1$ vertices, some vertex $u\in U\setminus\{v\}$ is not incident with any edge of $F'$. Let $H$ be the component of $G'-F'$ containing $u$. If $u$ is isolated, then so is $v$ in $G$, and $F'$ is feasible for $G$. Otherwise, $H$ is a biclique with bipartition $(A,B)$, where $u\in A$. Since no edge at $u$ was deleted,
\[
 B=N_{G'-F'}(u)=N_{G'}(u)=N_G(v).
\]
Restoring $v$ and all its incident edges therefore enlarges $H$ to the biclique with parts $(A\cup\{v\},B)$, without affecting any other component. Thus $F'$ is feasible for $G$.
\end{proof}

\begin{theorem}\label{thm:quadratic-kernel}
On $\{C_3,C_5\}$-free graphs, \problem\ admits a kernel with at most $4k^2+6k$ vertices.
\end{theorem}

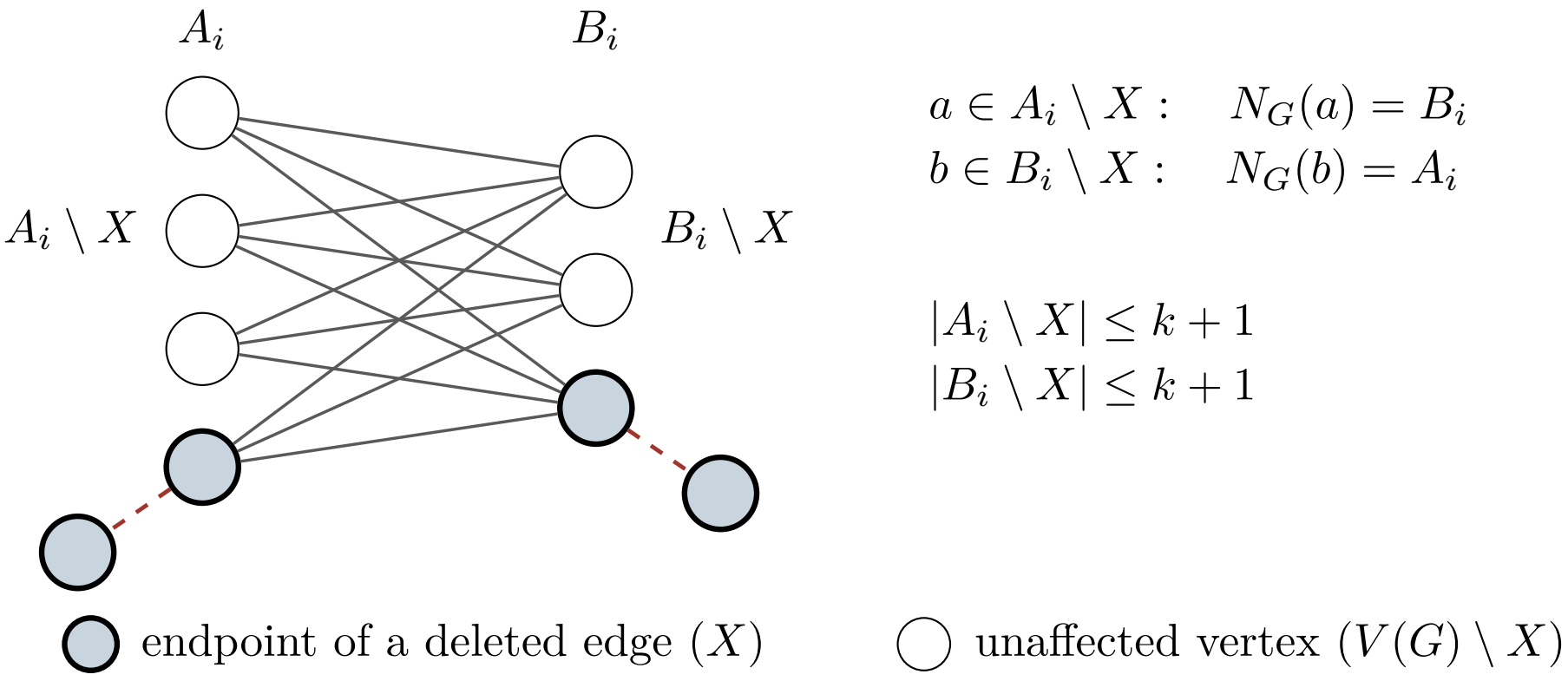
\begin{figure}[tbp]
  \centering
  \begin{tikzpicture}[font=\small]
    \node[vertex] (a1) at (0,3.0) {};
    \node[vertex] (a2) at (0,2.1) {};
    \node[vertex] (a3) at (0,1.2) {};
    \node[chosen] (a4) at (0,0.3) {};
    \node[vertex] (b1) at (3.0,2.55) {};
    \node[vertex] (b2) at (3.0,1.65) {};
    \node[chosen] (b3) at (3.0,0.75) {};
    \foreach \a in {a1,a2,a3,a4}
      \foreach \b in {b1,b2,b3}
        \draw[edge,black!65] (\a)--(\b);
    \node[chosen] (aext) at (-0.95,-0.35) {};
    \node[chosen] (bext) at (3.95,0.10) {};
    \draw[removed] (a4)--(aext);
    \draw[removed] (b3)--(bext);
    \node[anchor=south] at (0,3.35) {$A_i$};
    \node[anchor=south] at (3,3.35) {$B_i$};
    \node[anchor=east] at (-0.35,2.1) {$A_i\setminus X$};
    \node[anchor=west] at (3.35,2.1) {$B_i\setminus X$};
    \node[anchor=west,align=left] at (5.4,2.80)
      {$a\in A_i\setminus X:\quad N_G(a)=B_i$\\[2pt]
       $b\in B_i\setminus X:\quad N_G(b)=A_i$};
    \node[anchor=west,align=left] at (5.4,1.15)
      {$|A_i\setminus X|\le k+1$\\[2pt]
       $|B_i\setminus X|\le k+1$};
    \node[chosen,minimum size=4mm] at (-0.85,-1.05) {};
    \node[anchor=west] at (-0.60,-1.05)
      {endpoint of a deleted edge ($X$)};
    \node[vertex,minimum size=4mm] at (5.5,-1.05) {};
    \node[anchor=west] at (5.75,-1.05)
      {unaffected vertex ($V(G)\setminus X$)};
  \end{tikzpicture}
  \caption{Accounting for one output biclique in
  Theorem~\ref{thm:quadratic-kernel}. The two dashed edges are deleted; their
  external endpoints become singleton components in this example. All
  unaffected vertices in the same part have the entire opposite part as their
  original neighborhood, hence belong to one global false-twin class. The rule
  caps each such class at $k+1$; affected vertices are charged to $|X|\le 2k$
  across the whole graph.}
  \label{fig:biclique}
\end{figure}

\begin{proof}
Apply Reduction Rules~\ref{rule:remove-solved} and~\ref{rule:false-twin-cap} exhaustively in polynomial time. Suppose the reduced instance $(G,k)$ has a feasible deletion set $F$ of size at most $k$. Let $X=V(F)$ and let $H_1,\ldots,H_t$ be the components of $G-F$. By Lemma~\ref{lemma:component-accounting}, $|X|\le 2k$ and $t\le 2k$.

By Lemma~\ref{lemma:2club-biclique}, each $H_i$ is a biclique. A singleton component contributes no vertex outside $X$, again by Lemma~\ref{lemma:component-accounting}. For any nontrivial biclique $H_i$ with bipartition $(A_i,B_i)$, every vertex $a\in A_i\setminus X$ has lost no incident edge and therefore satisfies $N_G(a)=N_{H_i}(a)=B_i$. Thus all vertices of $A_i\setminus X$ belong to the same false-twin class and, by the inapplicability of Reduction Rule~\ref{rule:false-twin-cap}, there are at most $k+1$ of them. Symmetrically, $|B_i\setminus X|\le k+1$ (see Figure~\ref{fig:biclique}).

Each component thus contains at most $2(k+1)$ vertices outside $X$. Consequently,
\[
 |V(G)|\le |X|+2t(k+1)\le 4k^2+6k.
\]
If $|V(G)|>4k^2+6k$, return $(P_4,0)$; otherwise, return $(G,k)$.
\end{proof}

\begin{corollary}\label{cor:bicluster-kernel}
\BED\ admits a kernel with at most $4k^2+6k$ vertices.
\end{corollary}
\begin{proof}
The result follows from Lemma~\ref{lemma:2club-biclique} and Theorem~\ref{thm:quadratic-kernel}, since bipartite graphs belong to $\Gthirtyfive$ and both reduction rules preserve bipartiteness.
\end{proof}
\section{A Kernelization Lower Bound at Girth Four}\label{sec:lower-bound}
The preceding sections establish polynomial kernels for triangle-free graphs when either four-cycles or five-cycles are forbidden. We show that permitting both types of cycles is enough to rule out a polynomial kernel, even under a strong restriction on the input graphs. Let $\HH$ denote the class of connected graphs of girth exactly four that contain an induced five-cycle.

\begin{theorem}\label{thm:lower-bound}
Unless $\NP\subseteq\coNP/\poly$, \problem\ restricted to graphs in $\HH$ admits no polynomial compression and, in particular, no polynomial kernel.
\end{theorem}

We establish this result by an OR-cross-composition from \textsc{Vertex Cover}. The main difficulty is to encode the choice of one among many source instances without making the deletion budget depend polynomially on their number. To this end, we construct a binary selection tree and represent each of its vertices, as well as each source vertex, by a pair of vertices in the composed graph. A family of auxiliary vertices, called \emph{hubs}, forces each such pair to be either entirely inside or entirely outside a distinguished component of any feasible solution. Pairs outside that component represent selected vertices. Certain logical constraints force the selected vertices to include a root-to-leaf path and a vertex cover of the source graph associated with the selected leaf. Conversely, the hubs guarantee distance at most two for all remaining vertex pairs, except those involved in the logical constraints.

\subsection{Cross-Composition Framework and Input Normalization}\label{subsec:normalization}
We use the cross-composition framework of Bodlaender, Jansen, and Kratsch~\cite{Bodlaender2014}, building on the compression lower bounds of Fortnow and Santhanam~\cite{Fortnow2011}. An equivalence relation $\mathcal{R}$ on $\Sigma^*$ is a \emph{polynomial equivalence relation} if (i) membership of a pair $(x,y)$ in $\mathcal{R}$ can be decided in time polynomial in $|x|+|y|$, and (ii) every set of strings of length at most $s$ intersects at most $\poly(s)$ equivalence classes. An \emph{OR-cross-composition} from a language $L$ into a parameterized problem $Q$ is an algorithm that, given strings $x_1,\ldots,x_t$ from the same class of a polynomial equivalence relation, constructs an instance $(y,K)$ of $Q$ in time polynomial in $\sum_{i=1}^t|x_i|$, such that
\[
 (y,K)\in Q
 \iff \text{there exists }i\in\{1,\ldots,t\}\text{ with }x_i\in L,
\]
and
\[
 K\le \poly\Bigl(\max_{1\le i\le t}|x_i|+\log t\Bigr).
\]
If an NP-hard language OR-cross-composes into $Q$, then $Q$ admits no polynomial compression unless $\NP\subseteq\coNP/\poly$~\cite{Bodlaender2014}.

Our source language is the NP-complete problem \textsc{Vertex Cover}~\cite{GareyJohnson1979}: given a graph $G$ and a nonnegative integer $\ell$, decide whether $G$ has a vertex cover of size at most $\ell$. We use a standard explicit graph encoding and define $\mathcal{R}$ as follows. All malformed strings form one equivalence class, and all valid instances $(G,\ell)$ with $\ell\ge |V(G)|$ form a second class. Two other valid instances $(G_1,\ell_1)$ and $(G_2,\ell_2)$ are equivalent if $|V(G_1)|=|V(G_2)|$ and $\ell_1=\ell_2$. For an instance of encoding length at most $s$, the number $n$ of vertices satisfies $n\le s$, and every instance outside the first two classes satisfies $0\le\ell<n$. Thus the relation is polynomial-time decidable and induces at most $s^2+2$ classes on strings of length at most $s$.

For the first two classes, we return fixed \NO- and \YES-instances, respectively, in $\HH$. Such instances can be obtained from $C_5$ by replacing each of two consecutive vertices with two nonadjacent false twins, retaining all adjacencies between consecutive parts of the cycle. The resulting graph is triangle-free, contains both a four-cycle and an induced five-cycle, and has diameter two; hence it is a \YES-instance with budget zero. Adding a pendant vertex to any vertex of this graph results in a graph in $\HH$ of diameter at least three, giving a \NO-instance with budget zero.

It remains to consider $t$ instances $(G_1,\ell),\ldots,(G_t,\ell)$ on a common number $n\ge 1$ of vertices, where $0\le \ell<n$. By duplicating instances, which does not change the OR of their answers, we may assume that $t=2^h$ with $h\ge 1$. This increases the number of instances by at most a factor of two.

\subsection{A Deterministic Separating Family of Independent Sets}
To keep the number of hubs small, we use an auxiliary conflict graph and construct a family of independent sets that covers all its nonedges and separates all ordered pairs of vertices.

\begin{lemma}\label{lemma:separating-family}
Let $J$ be a graph on $m\ge 1$ vertices of maximum degree at most $D$, and let $d=\max\{1,D\}$. In polynomial time, one can deterministically construct a family $\mathcal{A}$ of at most
\[
 q=\left\lceil 16d^2\ln(4m^2)\right\rceil
\]
independent sets of $J$ satisfying the following properties:
\begin{enumerate}
\item For every pair of distinct nonadjacent vertices $u,v\in V(J)$, there is an $A\in\mathcal{A}$ with $\{u,v\}\subseteq A$.
\item For every ordered pair of distinct vertices $(u,v)$, there is an $A\in\mathcal{A}$ with $u\in A$ and $v\notin A$.
\end{enumerate}
\end{lemma}
\begin{proof}
We may assume $D\le m$ by replacing a larger upper bound with $m$. The proof uses the method of conditional expectations. Independently for each vertex $x\in V(J)$, set $X_x=1$ with probability $p=1/(2d)$ and $X_x=0$ otherwise. The set
\[
 A(X)=\{x\in V(J): X_x=1\text{ and }X_y=0\text{ for all }y\in N_J(x)\}
\]
is independent in $J$.

For a nonadjacent pair $\{u,v\}$, consider the event that $X_u=X_v=1$ and $X_y=0$ for all $y\in N_J(u)\cup N_J(v)$. This event ensures that $\{u,v\}\subseteq A(X)$, and its probability is at least
\[
 p^2(1-p)^{2D}
 \ge \frac{1}{4d^2}\left(1-\frac{1}{2d}\right)^{2d}
 \ge \frac{1}{16d^2},
\]
where the last inequality follows from $(1-1/(2d))^{2d}\ge 1/4$ for $d\ge 1$. Similarly, for an ordered pair $(u,v)$, the event that $X_u=1$ and $X_y=0$ for all $y\in N_J(u)\cup\{v\}$ ensures $u\in A(X)$ and $v\notin A(X)$. Since $D+1\le 2d$, the probability of this event is at least $p(1-p)^{D+1}\ge 1/(16d^2)$.

Refer to each of the two types of conditions as a requirement. There are at most $\binom{m}{2}+m(m-1)<3m^2/2$ requirements. Suppose that a subfamily has already been constructed, and let $\mathcal{U}$ be the set of requirements it does not satisfy. By linearity of expectation, the random assignment $X$ satisfies the sufficient events described above for at least $|\mathcal{U}|/(16d^2)$ requirements in expectation. Each such event is a conjunction of at most $2D+2$ literals. Given a partial assignment, its conditional probability is either zero or of the form $p^a(1-p)^b$ for nonnegative integers $a,b\le 2D+2$. Consequently, the conditional expectation of the number of satisfied sufficient events can be computed exactly in polynomial time using rational arithmetic. We fix the variables one at a time without decreasing this conditional expectation, obtaining an independent set that satisfies at least a $1/(16d^2)$ fraction of the remaining requirements.

Repeating the procedure until all requirements are satisfied yields at most $q$ sets: after $q$ iterations, the number of unmet requirements is less than
\[
 \frac{3m^2}{2}\left(1-\frac{1}{16d^2}\right)^q
 \le \frac{3m^2}{2}\exp\left(-\frac{q}{16d^2}\right)
 \le \frac{3}{8}.
\]
As this number is an integer, no requirement remains. The number of iterations and the work per iteration are polynomial in $m$.
\end{proof}

\subsection{Construction of the Composed Graph}
We now describe the construction of the output instance $(G^\star,K)$ in three stages.

\paragraph{Logical vertices and constraints.}
Construct a complete binary tree of height $h$ rooted at a vertex $r$, with leaves $\lambda_1,\ldots,\lambda_t$. For every $i\in\{1,\ldots,t\}$ and every $u\in V(G_i)$, introduce a \emph{payload vertex} $x_{i,u}$ adjacent to $\lambda_i$. Let $\LL$ consist of the tree vertices and the payload vertices, which we collectively call \emph{logical vertices}. Denote the set of tree edges and leaf-to-payload edges by $E_{\LL}$. The graph $(\LL,E_{\LL})$ is a tree on
\[
 m=|\LL|=(2t-1)+tn=t(n+2)-1
\]
vertices.

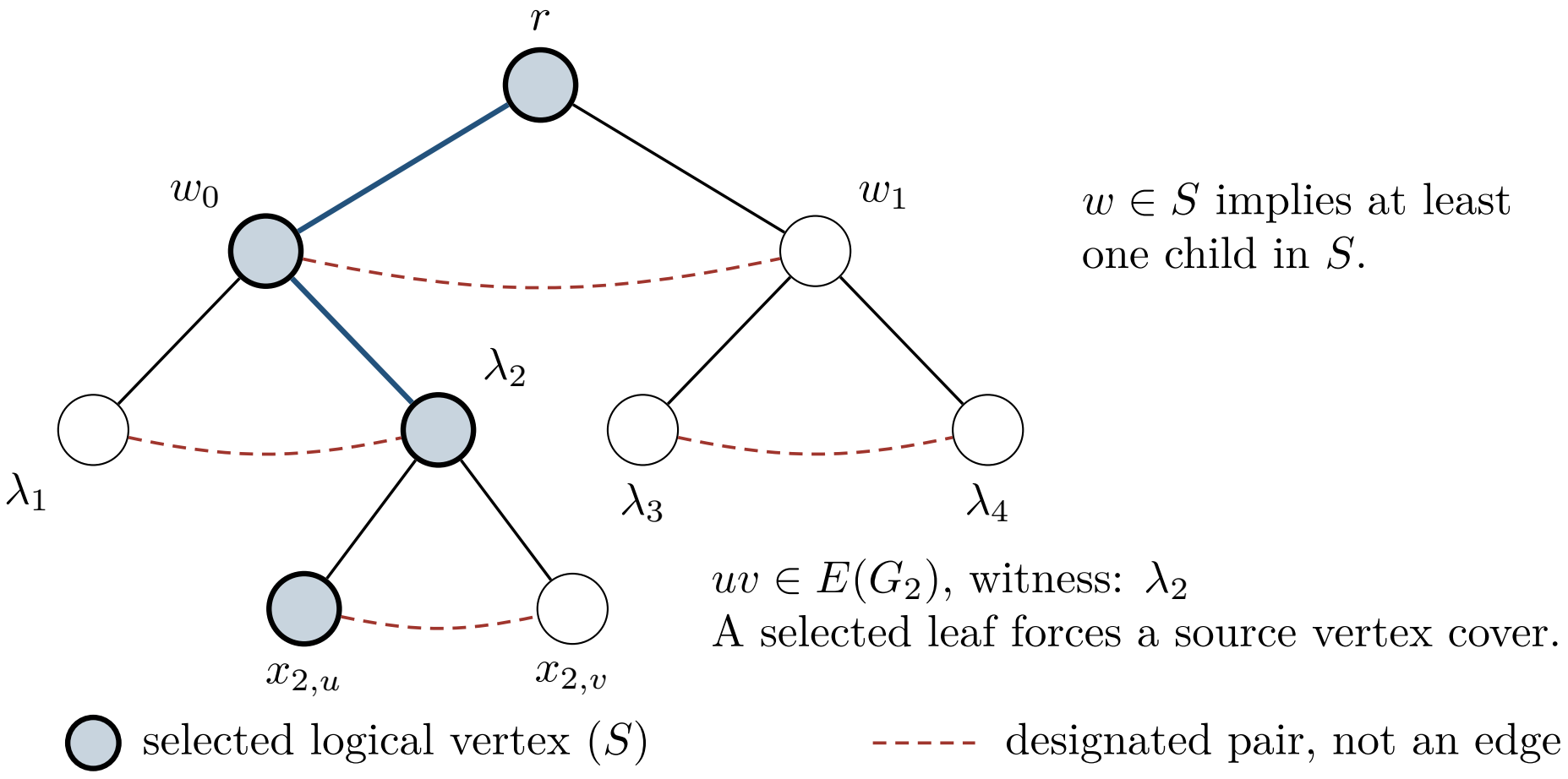
\begin{figure}[tbp]
  \centering
  \begin{tikzpicture}[font=\small]
    \node[chosen,label=above:$r$] (r) at (3.5,3.55) {};
    \node[chosen,label=above left:$w_0$] (w0) at (1.35,2.25) {};
    \node[vertex,label=above right:$w_1$] (w1) at (5.65,2.25) {};
    \node[vertex,label=below left:$\lambda_1$] (l1) at (0,0.85) {};
    \node[chosen,label=above right:$\lambda_2$] (l2) at (2.7,0.85) {};
    \node[vertex,label=below:$\lambda_3$] (l3) at (4.3,0.85) {};
    \node[vertex,label=below:$\lambda_4$] (l4) at (7,0.85) {};
    \node[chosen,label=below:$x_{2,u}$] (xu) at (1.65,-0.55) {};
    \node[vertex,label=below:$x_{2,v}$] (xv) at (3.75,-0.55) {};
    \draw[proofblue,very thick] (r)--(w0)--(l2);
    \draw[edge] (r)--(w1)--(l3);
    \draw[edge] (w1)--(l4);
    \draw[edge] (w0)--(l1);
    \draw[edge] (xu)--(l2)--(xv);
    \draw[constraint] (w0) to[bend right=12] (w1);
    \draw[constraint] (l1) to[bend right=12] (l2);
    \draw[constraint] (l3) to[bend right=12] (l4);
    \draw[constraint] (xu) to[bend right=12] (xv);
    \node[anchor=west,align=left] at (7.6,2.45)
      {$w\in S$ implies at least\\one child in $S$.};
    \node[anchor=west,align=left] at (4.7,-0.5)
      {$uv\in E(G_2)$, witness: $\lambda_2$\\
       A selected leaf forces a source vertex cover.};
    \node[chosen,minimum size=4mm] at (0,-1.6) {};
    \node[anchor=west] at (0.25,-1.6) {selected logical vertex ($S$)};
    \draw[constraint] (6.1,-1.6)--(6.9,-1.6);
    \node[anchor=west] at (7,-1.6) {designated pair, not an edge};
  \end{tikzpicture}
  \caption{The logical selector for $t=4$ ($h=2$), with the selected path
  $r,w_0,\lambda_2$ highlighted. Only two payload vertices at $\lambda_2$
  are displayed; all other payload vertices, mates, hubs, and guards are
  omitted. Dashed curves indicate designated pairs in $\mathcal{P}$ and
  are not edges of $G^\star$. Each pair has its parent or leaf as unique
  witness. Selection therefore propagates along a root--leaf path and then
  forces a cover of the corresponding source graph.}
  \label{fig:selector}
\end{figure}

Define a set $\mathcal{P}$ of unordered pairs of nonadjacent logical vertices, referred to as \emph{designated pairs}. Each such pair has an associated common neighbor, called its \emph{witness}:
\begin{enumerate}
\item For every internal vertex $w$ of the binary tree, its two children form a designated pair with witness $w$.
\item For every $i\in\{1,\ldots,t\}$ and every edge $uv\in E(G_i)$, the pair $\{x_{i,u},x_{i,v}\}$ is a designated pair with witness $\lambda_i$.
\end{enumerate}
The designated pairs are not edges of the composed graph. Rather, they define constraints on the auxiliary conflict graph
\[
 J=(\LL,E_{\LL}\cup\mathcal{P}).
\]
Set $D=\max\{4,n+2\}$. Then $\Delta(J)\le D$: the root has degree two, a nonroot internal vertex has at most three tree edges and one sibling edge, a leaf $\lambda_i$ has one parent, $n$ payload neighbors and one sibling edge, and a payload vertex $x_{i,u}$ has one leaf neighbor and at most $n-1$ neighbors arising from edges of $G_i$. Figure~\ref{fig:selector} illustrates the logical tree and the designated pairs.

\paragraph{Mates and hubs.}
For every logical vertex $v\in\LL$, introduce a distinct \emph{mate} $d_v$ and add the matching edge $vd_v$. Apply Lemma~\ref{lemma:separating-family} to $J$ to obtain an independent-set family $\mathcal{A}$. Compute a greedy proper coloring of $J$ with $c\le D+1$ nonempty color classes $C_1,\ldots,C_c$, and write $C(v)$ for the color class containing $v$. Define
\[
 s_0=h+1+\ell,\qquad R=Ds_0+1,
\]
and form the multiset
\[
 \mathfrak{A}=\mathcal{A}\uplus\{C_1,\ldots,C_c\}\uplus R\cdot\{\varnothing\},
\]
where $R\cdot\{\varnothing\}$ denotes $R$ indexed copies of the empty set. Let $B=|\mathfrak{A}|$ and set
\[
 K=(B+D)s_0.
\]
For each occurrence of a set $A$ in $\mathfrak{A}$, introduce a distinct hub $h_A$ and make it adjacent to all vertices of
\[
 Q_A=A\cup\{d_v:v\in\LL\setminus A\}.
\]
In particular, each hub is adjacent to exactly one endpoint of every matching edge $vd_v$. Whenever we refer to $h_A$ without specifying an index, we mean any one of the hubs associated with that independent set.

\paragraph{The central component and the root.}
Finally, add a set $T$ of $K+1$ vertices, each adjacent to every hub, and add $K+1$ degree-one vertices adjacent to the root $r$, called \emph{guards}. There are no further edges. Table~\ref{tab:adjacency} gives the complete adjacency specification of $G^\star$.

\begin{table}[tb]
\centering\small
\begin{tabular}{@{}p{0.24\linewidth}p{0.69\linewidth}@{}}
\toprule
Vertex type & Neighborhood in $G^\star$ \\
\midrule
Logical vertex $v\in\LL$ & Neighbors in $(\LL,E_{\LL})$, mate $d_v$, hubs $h_A$ with $v\in A$, and all guards (if $v=r$) \\
Mate $d_v$ & Logical vertex $v$ and hubs $h_A$ with $v\notin A$ \\
Hub $h_A$ & $Q_A=A\cup\{d_v:v\in\LL\setminus A\}$ and all vertices in $T$ \\
Vertex $z\in T$ & All hubs \\
Guard & The root $r$ only \\
\bottomrule
\end{tabular}
\caption{Neighborhoods of the five types of vertices in the composed graph.}\label{tab:adjacency}
\end{table}

\subsection{Structural Properties of the Composed Graph}
\begin{lemma}\label{lemma:output-class}
The constructed graph $G^\star$ belongs to $\HH$.
\end{lemma}
\begin{proof}
The hubs and $T$ induce a complete bipartite graph $K_{B,K+1}$. Every mate is adjacent to an empty-set hub, every logical vertex is adjacent to its mate, and every guard is adjacent to the root. Hence $G^\star$ is connected.

The logical edges and matching edges induce a tree, and guards have degree one. Vertices in $T$ have independent neighborhoods. Thus every triangle in $G^\star$ would contain a hub $h_A$ and two adjacent vertices in $Q_A$. This is impossible: the logical vertices in $Q_A$ form an independent set of $J$, the mates are pairwise nonadjacent, and $Q_A$ contains only one endpoint of every matching edge. Therefore, $G^\star$ is triangle-free. Since $B\ge 2$ and $|T|=K+1\ge 2$, the complete bipartite graph induced by the hubs and $T$ contains a four-cycle, and $\girth(G^\star)=4$.

To obtain an induced five-cycle, take any $v\in\LL$, an empty-set hub $h_\varnothing$, a vertex $z\in T$, and the hub associated with the color class $C(v)$. Then
\[
 v,d_v,h_\varnothing,z,h_{C(v)},v
\]
is a cycle on five distinct vertices by construction, and is induced because the graph is triangle-free. Hence $G^\star\in\HH$.
\end{proof}

\begin{lemma}[Unique witnesses]\label{lemma:unique-witness}
For every designated pair $\{a,b\}\in\mathcal{P}$ with witness $w$,
\[
 N_{G^\star}(a)\cap N_{G^\star}(b)=\{w\}.
\]
\end{lemma}
\begin{proof}
In the tree $(\LL,E_{\LL})$, the witness $w$ is the unique common neighbor of $a$ and $b$. Since $ab\in E(J)$, no independent set $A\in\mathfrak{A}$ contains both $a$ and $b$, and hence no hub is adjacent to both. Every mate and every guard has only one logical neighbor, while $T$ has no logical neighbors.
\end{proof}

\subsection{Soundness and Completeness of the Composition}
We first prove soundness. Fix a feasible deletion set $F\subseteq E(G^\star)$ with $|F|\le K$. We show that its structure determines a vertex cover of size at most $\ell$ in at least one source graph.

\begin{lemma}\label{lemma:central-component}
All hubs lie in the same connected component $M$ of $G^\star-F$.
\end{lemma}
\begin{proof}
Any two distinct hubs are joined by $K+1$ edge-disjoint paths of length two through $T$. At least one such path survives the deletion of at most $K$ edges.
\end{proof}

\begin{lemma}[Pair consistency]\label{lemma:pair-consistency}
For every logical vertex $v\in\LL$, either both $v$ and $d_v$ belong to $M$, or neither does.
\end{lemma}
\begin{figure}[tbp]
  \centering
  \begin{tikzpicture}[font=\small]
    \node[vertex,label=above:$v$] (v) at (1.8,3.1) {};
    \node[vertex,label=left:$d_v$] (d) at (0.1,1.8) {};
    \node[hub] (h1) at (0.65,0) {$h_{\varnothing}$};
    \node[vertex,label=below:$z\in T$] (z) at (3,0) {};
    \node[hub] (h2) at (3.65,1.8) {$h_{C(v)}$};
    \draw[edge] (v)--(d)--(h1)--(z)--(h2);
    \draw[edge] (h2)--(v);
    \node[anchor=west,align=left] at (5.0,2.55)
      {$N(v)\cap N(h_{\varnothing})=\{d_v\}$\\
       $v\in M\ \Longrightarrow\ d_v\in M$};
    \node[anchor=west,align=left] at (5.0,1.35)
      {$N(d_v)\cap N(h_{C(v)})=\{v\}$\\
       $d_v\in M\ \Longrightarrow\ v\in M$};
    \node[anchor=west] at (5.0,0.2)
      {Both hubs belong to the central component $M$.};
  \end{tikzpicture}
  \caption{The induced $C_5$ used in Lemma~\ref{lemma:output-class} also
  displays the two unique length-two paths underlying pair consistency
  (Lemma~\ref{lemma:pair-consistency}). Neighborhoods in the formulas are
  taken in the full graph $G^\star$. The hubs are in $M$, so omitting either
  required intermediate vertex would violate its diameter bound. Other
  vertices and edges are suppressed; membership of the displayed $z\in T$
  in $M$ is not needed for this argument.}
  \label{fig:pair}
\end{figure}
\begin{proof}
Suppose $v\in V(M)$ but $d_v\notin V(M)$. As all hubs belong to $M$, so does an empty-set hub $h_\varnothing$. By construction, $v$ and $h_\varnothing$ are nonadjacent and have $d_v$ as their unique common neighbor (see Figure~\ref{fig:pair}). Since $d_v$ lies outside $M$, their distance in $M$ exceeds two, a contradiction.

Conversely, suppose $d_v\in V(M)$ but $v\notin V(M)$. The hub $h_{C(v)}$ belongs to $M$, is nonadjacent to $d_v$, and shares only the common neighbor $v$ with $d_v$. Again, these two vertices have distance greater than two in $M$.
\end{proof}

In view of Lemma~\ref{lemma:pair-consistency}, define the set of \emph{selected} logical vertices as
\[
 S=\{v\in\LL:v,d_v\notin V(M)\}.
\]

\begin{lemma}\label{lemma:selected-set}
The set $S$ satisfies the following conditions:
\begin{enumerate}
\item $|S|\le s_0$;
\item $r\in S$;
\item for every designated pair $\{a,b\}\in\mathcal{P}$ with witness $w\in S$, at least one of $a$ and $b$ belongs to $S$.
\end{enumerate}
\end{lemma}
\begin{proof}
For every $v\in S$, the $B$ edges joining $\{v,d_v\}$ to the hubs must belong to $F$. These edges are distinct for different selected vertices. Since $B\ge R=Ds_0+1$, we obtain
\[
 B|S|\le |F|\le K=Bs_0+Ds_0<B(s_0+1),
\]
and therefore $|S|\le s_0$.

If $r\notin S$, then $r\in V(M)$ by Lemma~\ref{lemma:pair-consistency}. As there are $K+1$ guards, at least one guard $g$ remains adjacent to $r$ in $M$. The only neighbor of $g$ is $r$, which is nonadjacent to every empty-set hub. Thus $g$ and an empty-set hub in $M$ have distance at least three in $M$, a contradiction.

Finally, consider a designated pair $\{a,b\}$ with witness $w\in S$. If neither $a$ nor $b$ lies in $S$, then both belong to $M$. They are nonadjacent and their unique common neighbor $w$ (Lemma~\ref{lemma:unique-witness}) lies outside $M$. This contradicts $\diam(M)\le 2$.
\end{proof}

\begin{lemma}[Soundness]\label{lemma:soundness-cover}
If $(G^\star,K)$ is a \YES-instance, then at least one input graph $G_i$ has a vertex cover of size at most $\ell$.
\end{lemma}
\begin{proof}
By Lemma~\ref{lemma:selected-set}, the root belongs to $S$, and whenever an internal tree vertex belongs to $S$, at least one of its two children belongs to $S$. Consequently, $S$ contains a root-to-leaf path of $h+1$ vertices, ending at some leaf $\lambda_i$.

Let $C_i=\{u\in V(G_i):x_{i,u}\in S\}$. For every edge $uv\in E(G_i)$, the designated pair $\{x_{i,u},x_{i,v}\}$ has witness $\lambda_i\in S$. Lemma~\ref{lemma:selected-set} implies that $u$ or $v$ belongs to $C_i$; hence $C_i$ is a vertex cover of $G_i$. Its payload vertices are distinct from the $h+1$ selected tree vertices, so
\[
 |C_i|\le |S|-(h+1)\le s_0-(h+1)=\ell.\qedhere
\]
\end{proof}

\begin{lemma}[Completeness]\label{lemma:completeness-diameter}
If some input graph $G_i$ has a vertex cover $C_i$ of size at most $\ell$, then $(G^\star,K)$ is a \YES-instance.
\end{lemma}
\begin{proof}
Let $P_i$ be the vertex set of the path from $r$ to $\lambda_i$ in the binary tree. Define
\[
 S=P_i\cup\{x_{i,u}:u\in C_i\}.
\]
Since $|S|\le h+1+\ell=s_0$, we can afford to separate every selected pair from the hubs and delete all logical edges incident with $S$. More precisely, let $F_S$ consist of all $B$ edges joining $\{v,d_v\}$ to the hubs for every $v\in S$, together with all edges of $E_{\LL}$ with at least one endpoint in $S$. The matching and guard edges are retained. As every logical vertex has degree at most $D$ in $(\LL,E_{\LL})$, we have
\[
 |F_S|\le B|S|+D|S|\le (B+D)s_0=K.
\]

In $G^\star-F_S$, the root, its mate, and all guards form a star. Every other selected pair forms an isolated $K_2$ component. The hubs, $T$, and the pairs $\{v,d_v\}$ for $v\in\LL\setminus S$ form one connected component $M_0$: the hubs and $T$ induce a complete bipartite graph, and every unselected mate is still adjacent to an empty-set hub and to its logical vertex.

For every designated pair $\{a,b\}$ with both endpoints outside $S$, its witness $w$ also lies outside $S$. Indeed, the witness is a tree vertex, and, if $w$ were selected, it would lie on $P_i$. When $w$ is internal, one of its children also belongs to $P_i\subseteq S$; when $w=\lambda_i$, the vertex cover $C_i$ ensures that at least one of the two payload vertices is selected. Both possibilities contradict $a,b\notin S$.

It remains to show that $\diam(M_0)\le 2$. Table~\ref{tab:diameter-certificate} gives, for every pair of distinct vertices in $M_0$, either an edge or a common neighbor in $M_0$. Here the two properties of the independent-set family $\mathcal{A}$ handle nonadjacent pairs in $J$ and pairs consisting of a logical vertex and another mate, respectively. The remaining cases follow from the definition of the hubs, the logical edges, and the preceding witness observation. Thus all components of $G^\star-F_S$ have diameter at most two.
\end{proof}

\begin{table}[tb]
\centering\small
\begin{tabular}{@{}p{0.42\linewidth}p{0.51\linewidth}@{}}
\toprule
Pair in $M_0$ & Retained edge or common neighbor \\
\midrule
Two distinct hubs & Any vertex of $T$ \\
Two distinct vertices of $T$ & Any hub \\
A hub $h_A$ and a vertex $z\in T$ & Edge $h_Az$ \\
$y\in\{v,d_v\}$ and hub $h_A$ & Edge $yh_A$ if $y\in Q_A$; otherwise the other endpoint of $vd_v$ is a common neighbor \\
$y\in\{v,d_v\}$ and $z\in T$ & Hub $h_{C(v)}$ if $y=v$; otherwise an empty-set hub \\
Pair $v,d_v$ & Edge $vd_v$ \\
Distinct mates $d_u,d_v$ & Any empty-set hub \\
Logical vertex $u$ and mate $d_v$ with $u\neq v$ & A hub $h_A$ with $u\in A$ and $v\notin A$ (Property~2 of Lemma~\ref{lemma:separating-family}) \\
Distinct logical vertices $u,v$ with $uv\notin E(J)$ & A hub $h_A$ with $\{u,v\}\subseteq A$ (Property~1 of Lemma~\ref{lemma:separating-family}) \\
Logical vertices $u,v$ with $uv\in E_{\LL}$ & Edge $uv$ \\
Designated pair $\{u,v\}\in\mathcal{P}$ & Its unselected witness $w$ \\
\bottomrule
\end{tabular}
\caption{Distance certificates for the central component $M_0$. Every logical vertex appearing in the table lies outside $S$.}\label{tab:diameter-certificate}
\end{table}

\begin{proof}[Proof of Theorem~\ref{thm:lower-bound}]
By Lemmas~\ref{lemma:output-class}, \ref{lemma:soundness-cover}, and~\ref{lemma:completeness-diameter}, the constructed instance $(G^\star,K)$ satisfies the required input restriction and is a \YES-instance if and only if at least one source instance is a \YES-instance.

It remains to verify the bound on the output parameter and the running time. Let $s=\max_{1\le i\le t}|x_i|$ be the maximum encoding length of a source instance, and let $z=s+h+2$. Since $n\le s$, $\ell<n$, and $h=O(\log t)$, we have $D=O(z)$, $s_0=O(z)$, and $\ln m=O(\log t+\log n)=O(z)$. By Lemma~\ref{lemma:separating-family}, $|\mathcal{A}|=O(D^2\ln m)=O(z^3)$. Together with $c\le D+1$ and $R=Ds_0+1$, this gives $B=O(z^3)$ and hence
\[
 K=(B+D)s_0=O(z^4)=\poly(s+\log t).
\]
The graph has $2m+B+2(K+1)$ vertices, and all its vertices and edges can be constructed deterministically in time polynomial in the total size of the source instances. Thus the construction is an OR-cross-composition, and Theorem~\ref{thm:lower-bound} follows from the cross-composition theorem~\cite{Bodlaender2014}.
\end{proof}

\begin{corollary}\label{cor:no-kernel-general}
Unless $\NP\subseteq\coNP/\poly$, \problem\ admits no polynomial kernel on triangle-free graphs or on general graphs.
\end{corollary}
\begin{proof}
Since $\HH$ is a subclass of triangle-free graphs and of general graphs, a polynomial kernel for either larger class would give a polynomial compression for the restriction to $\HH$, contradicting Theorem~\ref{thm:lower-bound}.
\end{proof}

Theorem~\ref{thm:lower-bound} also rules out a polynomial kernel for the more general $s$-\textsc{Club Cluster Edge Deletion} problem parameterized by $s+k$, unless $\NP\subseteq\coNP/\poly$. Indeed, any such kernel would yield a polynomial compression for \problem\ by setting $s=2$. This answers the joint-parameter kernelization question raised by Gaikwad~\cite{GaikwadStructural2026}.

\section{NP-Completeness under Girth Restrictions}\label{sec:np-hardness}

The positive kernelization results established above apply to NP-complete restrictions of \problem. We show this by reducing from \textsc{Dominating Set} and using a simple subdivision property of the domination number. In fact, the problem remains NP-complete on bipartite graphs of arbitrarily large fixed girth.

For a graph $G$, let $\gamma(G)$ denote its domination number, that is, the minimum cardinality of a vertex set $D$ such that $N_G[D]=V(G)$.

\begin{lemma}[Star forests and domination]\label{lemma:star-forests-domination}
For every graph $G\in\mathcal{G}_{\geq6}$,
\[
 \opt(G)=|E(G)|-|V(G)|+\gamma(G).
\]
\end{lemma}
\begin{proof}
By Lemma~\ref{lemma:2club-girth6-star}, an edge set $F$ is feasible if and only if $G-F$ is a spanning star forest. If this forest has $t$ components, choosing one center from each star yields a dominating set of $G$. Thus $t\ge\gamma(G)$ and
\[
 |F|=|E(G)|-|V(G)|+t\ge |E(G)|-|V(G)|+\gamma(G).
\]

Conversely, let $D$ be a minimum dominating set of $G$. Assign each vertex outside $D$ to one of its neighbors in $D$, and retain precisely the edges specified by these assignments. The resulting graph is a spanning star forest with $|D|=\gamma(G)$ components, so the lower bound is attained.
\end{proof}

\begin{lemma}[Triple subdivision]\label{lemma:triple-subdivision}
Let $G'$ be obtained from a graph $G$ by replacing an edge $uv\in E(G)$ with a path $u,a,b,c,v$, where $a,b,c$ are new vertices of degree two. Then $\gamma(G')=\gamma(G)+1$.
\end{lemma}
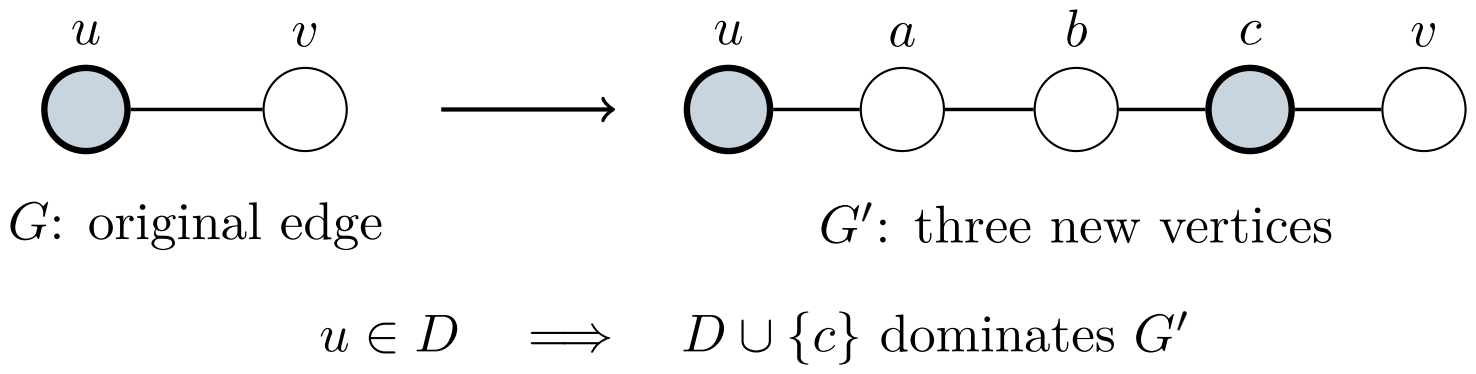
\begin{figure}[tbp]
  \centering
  \begin{tikzpicture}[font=\small]
    \node[chosen,label=above:$u$] (u) at (0,0) {};
    \node[vertex,label=above:$v$] (v) at (1.45,0) {};
    \draw[edge] (u)--(v);
    \node[anchor=north] at (0.725,-0.48) {$G$: original edge};
    \draw[->,thick] (2.35,0)--(3.50,0);
    \node[chosen,label=above:$u$] (up) at (4.25,0) {};
    \node[vertex,label=above:$a$] (a) at (5.40,0) {};
    \node[vertex,label=above:$b$] (b) at (6.55,0) {};
    \node[chosen,label=above:$c$] (c) at (7.70,0) {};
    \node[vertex,label=above:$v$] (vp) at (8.85,0) {};
    \draw[edge] (up)--(a)--(b)--(c)--(vp);
    \node[anchor=north] at (6.55,-0.48) {$G'$: three new vertices};
    \node[anchor=north] at (4.425,-1.2)
      {$u\in D\quad\Longrightarrow\quad D\cup\{c\}\text{ dominates }G'$};
  \end{tikzpicture}
  \caption{Triple subdivision in Lemma~\ref{lemma:triple-subdivision}.
  Filled circles illustrate the case $u\in D$: one additional dominator
  $c$ suffices, including when $v$ was dominated only by $u$. The reverse
  argument proves the exact identity $\gamma(G')=\gamma(G)+1$. Only the
  replaced edge and its endpoints are shown.}
  \label{fig:subdivision}
\end{figure}
\begin{proof}
Let $D$ be a minimum dominating set of $G$. Extend $D$ by adding $c$ if $u\in D$, adding $a$ if $u\notin D$ and $v\in D$, and adding $b$ otherwise (see Figure~\ref{fig:subdivision}). In each case, all three new vertices are dominated, and the endpoints $u$ and $v$ remain dominated despite the removal of $uv$. The resulting set dominates $G'$, proving $\gamma(G')\le\gamma(G)+1$.

For the reverse inequality, let $D'$ be a minimum dominating set of $G'$ and write $I=D'\cap\{a,b,c\}$. Since $b$ must be dominated, $I\neq\varnothing$. If $I=\{b\}$, then $D'\setminus I$ dominates $G$. If $I=\{a\}$, then $v\in D'$ is necessary to dominate $c$; hence $D'\setminus I$ dominates $G$, in particular $u$ via the restored edge $uv$. The case $I=\{c\}$ is symmetric. If $|I|\ge 2$, then $(D'\setminus I)\cup\{u\}$ dominates $G$: the restored edge $uv$ ensures that both endpoints are dominated, and no other original vertex could have been dominated by a vertex of $I$. In all cases, the resulting dominating set of $G$ has size at most $|D'|-1$. Therefore $\gamma(G)\le\gamma(G')-1$.
\end{proof}

\begin{theorem}\label{thm:np-hard-girth}
For every fixed integer $g\ge 6$, \problem\ is NP-complete on bipartite graphs of girth at least $g$.
\end{theorem}
\begin{proof}
Membership in NP follows by checking the diameters of the components after the proposed edge deletions. For NP-hardness, we reduce from \textsc{Dominating Set}~\cite{GareyJohnson1979}.

Fix an odd positive integer $q$ such that $3(3q+1)\ge g$. Given an instance $(G,\ell)$ of \textsc{Dominating Set}, let $n=|V(G)|$ and $m=|E(G)|$. Replace each edge of $G$ by a path of length $3q+1$, obtaining a graph $H$. This construction amounts to applying $q$ triple subdivisions along each original edge. By Lemma~\ref{lemma:triple-subdivision},
\[
 |V(H)|=n+3qm,\qquad |E(H)|=(3q+1)m,\qquad \gamma(H)=\gamma(G)+qm.
\]
Since $q$ is odd, every subdivision path has even length. Thus $H$ is bipartite: put all original vertices in one bipartition class and alternate the classes along each path. Every cycle of $H$ corresponds to a cycle of $G$ and has length at least $3(3q+1)\ge g$.

By Lemma~\ref{lemma:star-forests-domination},
\[
 \opt(H)=|E(H)|-|V(H)|+\gamma(H)=m-n+qm+\gamma(G).
\]
Set $k=m-n+qm+\ell$. The displayed equality gives $\opt(H)\le k$ if and only if $\gamma(G)\le\ell$. If $k<0$, the constructed instance cannot be positive since $\opt(H)\ge 0$; in this case, output the fixed negative instance $(P_4,0)$ instead. Otherwise, output $(H,k)$. The construction is polynomial-time because $q$ depends only on the fixed girth threshold $g$.
\end{proof}

\begin{corollary}\label{cor:np-hard-exact-girth}
For every fixed finite integer $g\ge 3$, \problem\ is NP-complete on graphs of girth exactly $g$. Moreover, for $g=4$, the problem is NP-complete on $C_5$-free bipartite graphs of girth four.
\end{corollary}
\begin{proof}
By Theorem~\ref{thm:np-hard-girth}, the problem is NP-complete on bipartite graphs of girth at least $\max\{6,g+1\}$. Given such an instance $(H,k)$, let $H'=H\uplus C_g$ and set $k'=k+\opt(C_g)$. Here $\opt(C_g)=0$ for $3\le g\le 5$. For $g\ge 6$, Lemma~\ref{lemma:2club-girth6-star} implies that any feasible deletion set partitions the cycle into paths on at most three vertices. At least $\lceil g/3\rceil$ such paths are needed, and partitioning the cycle into consecutive segments of at most three vertices attains this bound. Hence $\opt(C_g)=\lceil g/3\rceil$. This additive adjustment is a constant because $g$ is fixed. Since $H$ and $C_g$ are distinct components of $H'$, we have
\[
 \girth(H')=g \quad\text{and}\quad \opt(H')=\opt(H)+\opt(C_g).
\]
Consequently, $(H',k')$ is equivalent to $(H,k)$. If $g=4$, the graph $H'$ is bipartite and thus $C_5$-free.
\end{proof}

The restriction to finite girth in Corollary~\ref{cor:np-hard-exact-girth} is necessary. On forests, Lemma~\ref{lemma:star-forests-domination} reduces the problem to finding a minimum dominating set, which can be computed in linear time by dynamic programming.

\section{Conclusion}\label{sec:discussion}

We have resolved the longstanding open problem of polynomial kernelization for \problem\ on general graphs, ruling out even a polynomial compression under the standard complexity assumption. We complement this lower bound with a systematic study of the kernelization complexity under girth and other short-cycle restrictions, identifying the structural conditions that separate the existence of polynomial kernels from their nonexistence on triangle-free graphs.

Several directions merit further investigation. For graphs of girth at least five, a more refined analysis of the interaction between leaf neighborhoods and nonstar 2-clubs may substantially improve the constant in our linear kernel. It is also natural to seek a linear vertex kernel on $\{C_3,C_5\}$-free graphs, including the bipartite case, or establish a lower bound ruling out such a kernel.

\section*{Declaration of AI Use}
The main results of this paper were obtained by the authors in July 2026 through their own research, with AI assistance at that time limited to summarizing certain graph-theoretic properties. More recently, GPT-6.2 Sol was used to assist in checking mathematical proofs, improving the exposition, and polishing the manuscript. The authors take full responsibility for the originality, correctness, and content of this paper.

\bibliographystyle{plain}
\bibliography{2CCED_Submission_v3_references}

@inproceedings{Liu2012,
  author = {Hong Liu and Peng Zhang and Daming Zhu},
  title = {On Editing Graphs into {2-Club} Clusters},
  booktitle = {Frontiers in Algorithmics and Algorithmic Aspects in Information and Management (FAW-AAIM 2012)},
  series = {Lecture Notes in Computer Science},
  volume = {7285},
  pages = {235--246},
  publisher = {Springer},
  year = {2012},
  doi = {10.1007/978-3-642-29700-7_22}
}

@article{AbuKhzam2023,
  author = {Faisal N. Abu-Khzam and Norma Makarem and Maryam Shehab},
  title = {An Improved Fixed-Parameter Algorithm for {2-Club Cluster Edge Deletion}},
  journal = {Theoretical Computer Science},
  volume = {958},
  pages = {113864},
  year = {2023},
  doi = {10.1016/j.tcs.2023.113864}
}

@article{Tsur2024,
  author = {Dekel Tsur},
  title = {Algorithms for {2-club} Cluster Deletion Problems Using Automated Generation of Branching Rules},
  journal = {Theoretical Computer Science},
  volume = {984},
  pages = {114321},
  year = {2024},
  doi = {10.1016/j.tcs.2023.114321}
}

@article{Figiel2021,
  author = {Aleksander Figiel and Anne-Sophie Himmel and Andr{\'e} Nichterlein and Rolf Niedermeier},
  title = {On {2-Clubs} in Graph-Based Data Clustering: Theory and Algorithm Engineering},
  journal = {Journal of Graph Algorithms and Applications},
  volume = {25},
  number = {1},
  pages = {521--547},
  year = {2021},
  doi = {10.7155/jgaa.00570}
}

@article{Crespelle2023,
  author = {Christophe Crespelle and P{\aa}l Gr{\o}n{\aa}s Drange and Fedor V. Fomin and Petr A. Golovach},
  title = {A Survey of Parameterized Algorithms and the Complexity of Edge Modification},
  journal = {Computer Science Review},
  volume = {48},
  pages = {100556},
  year = {2023},
  doi = {10.1016/j.cosrev.2023.100556}
}

@inproceedings{AbuKhzam2025,
  author = {Faisal N. Abu-Khzam and Tom Davot and Lucas Isenmann and Sergio Thoumi},
  title = {On the Complexity of {2-Club Cluster Editing} with Vertex Splitting},
  booktitle = {Computing and Combinatorics (COCOON 2025), Part II},
  editor = {Fedor V. Fomin and Mingyu Xiao},
  series = {Lecture Notes in Computer Science},
  volume = {15984},
  pages = {3--14},
  publisher = {Springer Nature Singapore},
  year = {2026},
  note = {Conference held in 2025; published proceedings dated 2026},
  doi = {10.1007/978-981-95-0218-9_1}
}

@misc{Gaikwad2026,
  author = {Ajinkya Gaikwad},
  title = {Kernelization of {2-Club Cluster Edge Deletion} on Interval Graphs},
  year = {2026},
  eprint = {2609.01021},
  archivePrefix = {arXiv},
  primaryClass = {cs.DS},
  howpublished = {\url{https://arxiv.org/abs/2609.01021v1}},
  note = {Version 1, September 1, 2026}
}

@book{GareyJohnson1979,
  author = {Michael R. Garey and David S. Johnson},
  title = {Computers and Intractability: A Guide to the Theory of {NP}-Completeness},
  publisher = {W. H. Freeman},
  year = {1979}
}

@article{HoffmanSingleton1960,
  author = {Alan J. Hoffman and Robert R. Singleton},
  title = {On {Moore} Graphs with Diameters 2 and 3},
  journal = {IBM Journal of Research and Development},
  volume = {4},
  number = {5},
  pages = {497--504},
  year = {1960},
  doi = {10.1147/rd.45.0497}
}

@article{Bodlaender2014,
  author = {Hans L. Bodlaender and Bart M. P. Jansen and Stefan Kratsch},
  title = {Kernelization Lower Bounds by Cross-Composition},
  journal = {SIAM Journal on Discrete Mathematics},
  volume = {28},
  number = {1},
  pages = {277--305},
  year = {2014},
  doi = {10.1137/120880240}
}

@article{Fortnow2011,
  author = {Lance Fortnow and Rahul Santhanam},
  title = {Infeasibility of Instance Compression and Succinct {PCP}s for {NP}},
  journal = {Journal of Computer and System Sciences},
  volume = {77},
  number = {1},
  pages = {91--106},
  year = {2011},
  doi = {10.1016/j.jcss.2010.06.007}
}

@inproceedings{Guo2008,
  author = {Jiong Guo and Falk H{\"u}ffner and Christian Komusiewicz and Yong Zhang},
  title = {Improved Algorithms for Bicluster Editing},
  booktitle = {Theory and Applications of Models of Computation (TAMC 2008)},
  series = {Lecture Notes in Computer Science},
  volume = {4978},
  pages = {445--456},
  publisher = {Springer},
  year = {2008}
}

@inproceedings{Bathie2021,
  author = {Gabriel Bathie and Nicolas Bousquet and Th{\'e}o Pierron},
  title = {{(Sub)linear} Kernels for Edge Modification Problems Towards Structured Graph Classes},
  booktitle = {16th International Symposium on Parameterized and Exact Computation (IPEC 2021)},
  series = {Leibniz International Proceedings in Informatics},
  volume = {214},
  pages = {8:1--8:14},
  publisher = {Schloss Dagstuhl--Leibniz-Zentrum f{\"u}r Informatik},
  year = {2021},
  doi = {10.4230/LIPIcs.IPEC.2021.8}
}

@article{Lafond2024,
  author = {Manuel Lafond},
  title = {Improved Kernelization and Fixed-Parameter Algorithms for Bicluster Editing},
  journal = {Journal of Combinatorial Optimization},
  volume = {47},
  number = {5},
  pages = {90},
  year = {2024},
  doi = {10.1007/s10878-024-01186-y}
}

@article{GaikwadStructural2026,
  author = {Ajinkya Gaikwad},
  title = {On the Parameterized Complexity of {$s$-Club Cluster Edge Deletion}},
  journal = {Journal of Computer and System Sciences},
  volume = {161},
  pages = {103820},
  year = {2026},
  doi = {10.1016/j.jcss.2026.103820}
}
\end{document}